\documentclass[12pt]{article}
\usepackage[T1]{fontenc}
\usepackage[utf8]{inputenc}
\usepackage{lmodern,amsmath,amssymb,graphicx,booktabs,longtable,array,calc,setspace,geometry,hyperref,xurl,textcomp}
\usepackage[backend=biber,style=numeric-comp,sorting=none,giveninits=true,maxbibnames=6,minbibnames=3,doi=true,url=true,isbn=false]{biblatex}
\hypersetup{hidelinks}
\title{Deep Learning and Causal Inference in Preclinical Drug Discovery: From Prediction to Causal Evidence}
\newif\ifshowauthors
\showauthorstrue 
\ifshowauthors
\author{Siddhesh Kulkarni$^{1}$ \and Carter Allen$^{2}$ \and Miles Xi$^{2}$ \and Leon Shi$^{3}$ \and Yushi Liu$^{2,*}$}
\else
\author{}
\fi
\date{}
\begin{document}
\maketitle
\ifshowauthors
\begin{center}\small $^{1}$Bristol Myers Squibb, 5 Giralda Farms, Madison, NJ 07940; $^{2}$Eli Lilly and Company, Indianapolis, IN 46285, USA; $^{3}$Pfizer Inc., New York, NY 10001, USA; 
$^{*}$Corresponding author: Yushi Liu; liu\_yushi@lilly.com\end{center}
\fi
\noindent\textit{Review Article}
\begin{abstract}
\textbf{Introduction:} Deep learning is increasingly used in preclinical research, yet predicting a phenotype, forecasting a perturbation response, estimating an intervention effect, and identifying a biological mechanism are distinct scientific tasks.

\textbf{Areas covered:} This critical narrative review introduces causal inference concepts and examines deep learning, causal representations, single-cell perturbation experiments, dose-response modeling, and biological knowledge graphs. An illustrative purposive assessment of eight studies and methodological benchmarks informs an estimand-first framework linking scientific questions, experimental design, identification assumptions, model comparisons, and validation. The evidence sample is not a systematic literature search or a validated scoring instrument.

\textbf{Expert opinion:} Deep learning can support nonlinear modeling and prediction across biological contexts, but predictive performance does not establish causal identification. Model choice should depend on the intended experimental decision, credible alternatives, and evidence appropriate to the claim. Independent biological validation, uncertainty assessment, and prospective comparisons of model-guided interventions are priorities for translating predictive advances into reliable preclinical decisions.
\end{abstract}
\section*{Article highlights}
\begin{itemize}
\item Predicting a perturbation response and identifying a causal effect are distinct scientific tasks.
\item Randomized guide assignment and achieved knockdown require different identification arguments.
\item Biological knowledge graphs can improve prediction and prioritize experiments without establishing causal graph edges.
\item An estimand-first framework connects preclinical questions to design, baselines, uncertainty, and validation.
\item An illustrative eight-study audit motivates claim-specific evaluation and prospective experimental follow-up.
\end{itemize}

\section{Introduction}

Preclinical drug development uses AI and machine learning to prioritize targets, integrate multi-omics data, and predict genetic or chemical perturbation responses.

Pooled CRISPR screens coupled with single-cell transcriptomics characterize molecular responses to many genetic perturbations in parallel \cite{Dixit2016,Replogle2022}.

Associational predictions can be valuable, but preclinical decisions often concern interventions: would protein inhibition alter a phenotype, or would a cell-line response persist in an organoid? Such questions require more than predictive accuracy; well-controlled interventions may identify effects without complex neural networks \cite{Michoel2023,Hernan2020}.

Causal AI encompasses distinct tasks: predicting observed endpoints, forecasting unseen perturbation responses, estimating contrasts between potential outcomes, and inferring mechanisms. Each requires different evidence. For example, randomized CRISPR guide assignment may support an assignment effect, but achieved knockdown or direct gene regulation requires further assumptions. Specify the intervention, comparator, unit, and outcome before selecting an algorithm \cite{Pearl2009,Hernan2020}.

Causal inference provides the language for these distinctions through potential outcomes, structural causal models, experimental design, and identification assumptions \cite{Pearl2009,Imbens2020}. In a randomized experiment, intervention assignment may be independent of baseline characteristics, but that protection does not automatically extend to realized molecular perturbation, selection into a measured sample, or mechanistic mediation. In observational or incompletely randomized settings, uncontrolled common causes and inappropriate conditioning can further distort effect estimates. These issues are particularly important in pooled screens, where CRISPR guide detection, cell survival, cell-cell communication (a potential source of interference), and the number of independent experimental replicates can affect interpretation even when many individual cells are measured \cite{Replogle2022,Frangakis2002}.

Neural networks can model nonlinear dose responses, molecular interactions, and high-dimensional cell states; graph architectures can incorporate biological knowledge. However, graph annotations and physical interactions are not automatically causal edges. Evaluate these models against plausible alternatives for a defined scientific target and design \cite{Scholkopf2021,Shalit2017,Serra2025}.

The surrounding literature is substantial. Michoel and Zhang \cite{Michoel2023} introduce causal inference across drug discovery and development; Jiao et al. \cite{Jiao2024} and Kaddour et al. \cite{Kaddour2025} survey causal machine learning more broadly; and Lee et al. \cite{Lee2026} examine methodological and regulatory considerations for causal AI in drug development, with particular attention to confounding control. Crucially, Dimitrov et al. \cite{Dimitrov2026} already connect single-cell interpretation, extrapolation, perturbation modeling, underlying assumptions, and method selection. Accordingly, novelty cannot rest on offering the first overview of causal AI in drug discovery, the first causal primer for biomedical scientists, or the first taxonomy of single-cell perturbation models. The relevant opportunity is narrower: a preclinical, cross-application evaluation of which causal claims are warranted by experimental evidence and when additional neural complexity improves the scientific decision.

Recent perturbation-prediction benchmarks have questioned whether increasingly complex perturbation-prediction models consistently outperform simpler alternatives \cite{AhlmannEltze2025}. Wei et al. \cite{Wei2026} compared 27 methods on 29 single-cell datasets and highlighted important differences across generalization tasks and cellular contexts. Miller et al. \cite{Miller2026}, however, showed that commonly used prediction metrics can lack sensitivity to perturbation-specific signal and that deep models can outperform uninformative baselines under better-calibrated metrics. These findings do not establish a universal winner: improvement over an uninformative mean predictor is different from improvement over a strong statistical estimator, and neither constitutes proof of a molecular mechanism. The appropriate comparison depends on the scientific question, the baseline, the performance metric, and independent evidence supporting the claim.

Our estimand-first assessment asks five questions: What is the scientific claim? What is the causal quantity or predictive target? Which design and assumptions identify it? What does deep learning add over statistical or mechanistic alternatives? What validation, uncertainty assessment, and transportability evidence support the conclusion?

We illustrate this framework with a purposive sample of eight studies and benchmarks spanning randomized perturbations, response prediction, and mechanism-oriented research. This critical narrative synthesis is neither a systematic review nor a validated scoring instrument.

\section{Causal Inference Essentials: A Short Tutorial}\label{causal-inference-essentials-a-short-tutorial}

\subsection{Association, intervention, and counterfactuals}\label{association-intervention-and-counterfactuals}

Suppose cells expressing more of gene G tend to show stronger drug responses. A predictive model may use G to forecast response. This is an association: it does not establish that deliberately lowering G would change drug response. An underlying cell state, another regulator, or assay conditions could influence both gene expression and the measured phenotype.

An intervention is a deliberate change with a defined comparator, such as assigning a CRISPR guide targeting G rather than a non-targeting control guide. A counterfactual asks what the same experimental unit would have shown under the alternative assignment. We cannot usually observe both outcomes for that unit, so credible causal comparisons depend on experimental design and assumptions, not on predictive accuracy alone \cite{Pearl2009,Hernan2020}.

\subsection{Potential outcomes and the effect we want}\label{potential-outcomes-and-the-effect-we-want}

Let A = 1 denote assignment to a specified guide targeting gene G and A = 0 assignment to a prespecified non-targeting control. For experimental unit i, $Y_i(1)$ and $Y_i(0)$ are its potential outcomes under these two assignments. Their difference is the individual causal effect, but the two outcomes cannot ordinarily be observed together. An average treatment effect (ATE) is:

\[\tau=\mathbb{E}[Y(1)-Y(0)].\]

When a pre-intervention characteristic X, such as donor or cell line, changes the response, a conditional average treatment effect (CATE) may be more useful:

\[\tau(x)=\mathbb{E}[Y(1)-Y(0)\mid X=x].\]

For a continuous intervention such as administered drug dose a, the target may instead be the mean dose-response curve $m(a)=\mathbb{E}[Y(a)]$. Before fitting a model, specify the intervention, comparator, outcome, unit, and target biological context. The \textquotesingle effect of a gene knockout\textquotesingle{} is not a complete estimand without these details; different CRISPR controls define different comparisons \cite{Curth2021,Abecassis2025}.

Importantly, assignment of a cell to a guide is not identical to the knockdown actually achieved, due to factors like cell cycle determining the degree of realized knockdown. Randomization can support an effect of guide assignment, whereas estimating the effect of realized knockdown depth generally requires additional assumptions or experimental design. The later Perturb-seq section develops this distinction in detail.

\subsection{Why experimental design and assumptions matter}\label{why-experimental-design-and-assumptions-matter}

In a properly implemented randomized experiment, assignment is independent of pre-intervention characteristics on average. This supports an assignment-effect comparison if outcomes are measured without consequential selection or interference. In observational studies, pre-existing factors can influence both intervention choice and phenotype; these common causes are confounders. Neither a neural network nor adjustment for every measured variable automatically removes bias.

Three core assumptions are useful to remember. Consistency asks whether the intervention is sufficiently well defined so that an observed outcome matches its potential outcome under that intervention. Exchangeability asks whether the compared groups are otherwise comparable, through randomization or adequate adjustment for measured common causes. Positivity asks whether the relevant interventions could occur in the biological contexts being compared. Causal interpretation may additionally require no consequential interference between experimental units and careful handling of missing or selected outcomes \cite{Hernan2020,Imbens2020}.

Preclinical complications make these assumptions concrete. Off-target guide effects and variable knockdown can complicate interpreting guide-assignment effects as effects of the intended molecular target; batch and plate effects can distort comparisons; and only surviving or successfully captured cells may be observed.

A cell cluster or knockdown measurement recorded after assignment can itself be affected by treatment, so conditioning on it can change the estimand or introduce selection bias. Finally, many cells from one biological replicate are not equivalent to the same number of independent replicates: uncertainty must respect the experimental unit and the assignment design.

\subsection{Causal diagrams in plain language}\label{causal-diagrams-in-plain-language}

A directed acyclic graph (DAG) is a picture of proposed causal relationships, not a proof that those relationships are true. Let B be a pre-intervention experimental context, A the assigned intervention, and Y the measured phenotype. In an observational setting, B may affect both A and Y, giving the back-door path $A\leftarrow B\rightarrow Y$, alongside the pathway $A\rightarrow Y$ that we want to study. A suitable adjustment set may block the back-door path if the graph and measurement assumptions are credible; randomizing A instead removes the systematic dependence of assignment on B \cite[sec.~3.3]{Pearl2009}; \cite[chap.~7]{Hernan2020}.

A further caution is that a biological knowledge graph does not automatically specify such a causal DAG: \textquotesingle interacts with\textquotesingle{} and \textquotesingle is associated with\textquotesingle{} are not necessarily arrows describing intervention effects. Likewise, controlling for a variable caused by A is not the same as controlling for a pre-intervention confounder. This distinction will matter when we discuss mechanisms and knowledge-graph-informed deep models \cite{Michoel2023}.

\subsection{\texorpdfstring{ Putting the concepts together: A pooled CRISPR example}{ Putting the concepts together: A pooled CRISPR example}}\label{putting-the-concepts-together-a-pooled-crispr-example}

Consider a pooled CRISPR screen in which guide RNAs are delivered to cells through lentiviral transduction, and guide identities and gene expression are determined by sequencing after perturbation. Four questions may be asked of the same data. \textquotesingle Can we predict post-perturbation expression?\textquotesingle{} is a prediction task. \textquotesingle What is the average effect of assignment to a guide targeting G versus a non-targeting guide?\textquotesingle{} is a causal contrast when the assignment and measurement design support it. \textquotesingle Did the response occur through pathway M?\textquotesingle{} is a mechanistic or mediation question needing additional assumptions and evidence. \textquotesingle Will the response persist in another cell type or an animal model?\textquotesingle{} is a transportability question requiring data or assumptions about the new system.

These questions must not share one undifferentiated validation metric. Held-out prediction checks forecasting; replicated randomized comparisons support assignment effects; pathway perturbation or rescue can strengthen a mechanism claim; and cross-system experiments test external validity. The next sections discuss where deep learning may help with each task without itself providing the missing causal identification.

\section{Where Deep Learning Enters Causal Inference}\label{where-deep-learning-enters-causal-inference}

Deep learning can estimate nonlinear outcome regressions, assignment probabilities, latent representations, or intervention-response functions in high-dimensional settings \cite{Shalit2017,Scholkopf2021}. Causal interpretation depends on the design and identification argument.

Separate the scientific contrast, its identification, and its estimation. Neural networks contribute to estimation; for randomized guide comparisons, simple mean differences may suffice unless a further goal, such as heterogeneity or transfer, justifies complexity.

\subsection{Three families of approaches}\label{three-families-of-approaches}

\textbf{Flexible effect estimation.} Traditional regression, hierarchical models, penalized estimators, and tree-based methods are important comparators for neural outcome models. When treatment assignment is observational and measured-confounding assumptions are defensible, doubly robust or orthogonal-score methods can combine flexible nuisance models with effect estimation. Cross-fitting can reduce overfitting bias; the nuisance learners may be linear, tree-based, or neural \cite{Chernozhukov2018}. Such procedures still depend on valid causal identification and appropriate independent sampling units. Randomized assignment should not be treated as an observational propensity-score problem without a reason.

\textbf{Causal representation learning.} Neural networks may compress high-dimensional molecular measurements, such as multi-omics data, into representations used for predicting intervention responses or estimating heterogeneous effects. Balanced-representation approaches, for example, seek treated/control representations that facilitate effect prediction under measured-confounding assumptions \cite{Shalit2017}. In a properly randomized design, balancing is not needed to identify the randomized assignment effect; representation learning instead needs to justify its benefit for precision, biological interpretability, or transport. A learned embedding is not automatically a causal factor \cite{Scholkopf2021}.

\textbf{Mechanism-aware and generative modeling.} Deep models can incorporate pathway structure, knowledge graphs, latent variables, or generative components to predict outcomes following perturbations. The accompanying biological structure may improve generalization or select plausible experiments, as the GEARS, TxPert, and DrugCell examples illustrate later. However, a graph-constrained architecture, accurate simulated perturbation, or convincing pathway visualization does not by itself identify direct effects, mediation, or a gene regulatory mechanism. Such claims require a separate causal argument and independent intervention evidence \cite{Berrevoets2023,Jiao2024}.

\subsection{Matching methods to preclinical questions}\label{matching-methods-to-preclinical-questions}

Table~\ref{tab:2} links scientific questions to causal or predictive targets, baseline methods, and validation requirements.

A related distinction also separates effect estimation from effect prediction. A randomized experiment can identify the average effect of an assigned guide in the tested system. Predicting an unmeasured perturbation, a new cell type, or a drug intervention may demand stronger modeling and transportability assumptions. The scientifically appropriate baseline changes with the task and should receive comparable input data and prior information.

Benchmarks require strong baselines, clear controls, and perturbation-sensitive metrics \cite{AhlmannEltze2025,Miller2026}.

\section{Preclinical Applications and Structured Biological Knowledge}\label{preclinical-applications-and-structured-biological-knowledge}

The applications below are deliberately assessed at the level of a scientific claim rather than a model name. For each example, we distinguish an experimentally supported intervention contrast, prediction of an unmeasured response, and a proposed mechanism. These are not interchangeable achievements: the experimental design can identify one contrast while the neural model extrapolates to another setting, and a biologically plausible graph can guide experiments without proving its arrows are causal. The case comparison at the end of this section is an illustrative, literature-grounded audit, not an exhaustive evaluation of the field.

\subsection{Target identification, validation, and mechanism of action}\label{target-identification-validation-and-mechanism-of-action}

Causal reasoning is central to target validation: an association between a gene and a phenotype may generate a hypothesis, but perturbation evidence is more directly relevant to the consequences of targeting that gene. Methods that integrate genetic, functional, and mechanistic evidence may help prioritize experimental hypotheses. The difficult task is to distinguish target association, target perturbation effects, and the mechanisms responsible for those effects \cite{Michoel2023}.

Human genetic evidence, particularly Mendelian randomization (MR), can complement preclinical perturbation experiments by helping prioritize potential drug targets and assess whether observed associations are consistent with causal effects. In MR, genetic variants associated with an exposure, such as the activity of a candidate drug target, are used as instrumental variables; unlike treatment assignment in a randomized trial, their validity depends on additional genetic and causal assumptions \cite{DaveySmith2003,Sanderson2022}. Under its instrumental variable assumptions, MR can provide evidence about the causal effect of an exposure on a disease outcome while reducing certain concerns about confounding and reverse causation that arise in conventional observational studies. MR analysis is valid only if three assumptions hold with respect to the instrumental variable: it changes the exposure (relevance), it shares no common cause with the outcome (independence), and it affects the outcome only through the exposure (exclusion restriction). The analogy between MR and a randomized trial is therefore useful but imperfect \cite{Swanson2017}.

MR can help distinguish biomarkers associated with disease from exposures that may have causal effects. For example, although higher HDL cholesterol is observationally associated with lower myocardial infarction risk, genetic variants that raise HDL were not associated with a corresponding reduction in risk \cite{Voight2012}. This illustrates how genetic evidence can challenge causal interpretations based on observational associations alone.

MR estimates answer a different question from the preclinical estimands as discussed below. A germline variant represents a small, lifelong shift in target activity, whereas a drug or a genetic knockdown is a larger, shorter duration intervention. MR is therefore most informative about the direction and on-target nature of an effect rather than the corresponding treatment effect estimation \cite{Gill2021}. Used together, human genetics indicates which targets matter in people, while perturbation experiments can resolve the cell types and downstream programs through which an effect operates.

\subsection{Single-cell perturbations and multi-omics}\label{single-cell-perturbations-and-multi-omics}

Perturb-seq and related platforms combine genetic interventions with single-cell readouts, making it possible to characterize cell-state responses to targeted perturbations \cite{Dixit2016,Adamson2016}. In the past decade, the field of single-cell perturb-seq has grown from considering targeted panels of genetic perturbations in canonical cell lines, to atlas-level initiatives like the 1 Billion Cell Atlas, which seeks to catalogue genome-wide perturbation responses across hundreds of cell-lines related to key therapeutic areas in the biopharmaceutical industry \cite{Illumina2026}. These atlas-level initiatives are particularly appealing for deep learning because many outcomes are measured simultaneously and heterogeneity across cellular contexts can be thoroughly explored. Nevertheless, recent comparative evaluations caution against assuming that neural models outperform well-designed simpler predictors. In the specific settings studied by Ahlmann-Eltze, Huber, and Anders \cite{AhlmannEltze2025}, simple linear baselines were competitive or stronger; broader benchmarks such as Wei et al. \cite{Wei2026} motivate evaluation across perturbations and cell types. Benchmark conclusions also depend on the evaluation metric and whether perturbation-specific signal is detected \cite{Miller2026}. These are model-performance findings, not proof that any architecture identifies a causal mechanism.

Many pooled single-cell perturbation screens are designed so that guide assignment is approximately randomized across cells; the lentiviral delivery and multiplicity-of-infection process must nevertheless be considered in analyzing the realized assignments \cite{Replogle2022}. Experimental perturbation assignment distinguishes such designs from conventional single-cell RNA-seq, which tends to be observational at the subject or patient-level. While the introduction of randomization to single-cell genomics does open the door to causal inference, researchers must remain disciplined and refrain from making causal statements where the data do not support such inference, or where the necessary assumptions have not been made. In the following section, we separate what causal inference perturb-seq makes identifiable by design, what inference requires further assumptions beyond the experimental design itself, and what inference is likely still out of reach for even the most advanced methods.

\subsubsection{What randomization identifies}\label{what-randomization-identifies}

\begin{figure}[htbp]
\centering
\includegraphics[width=\linewidth]{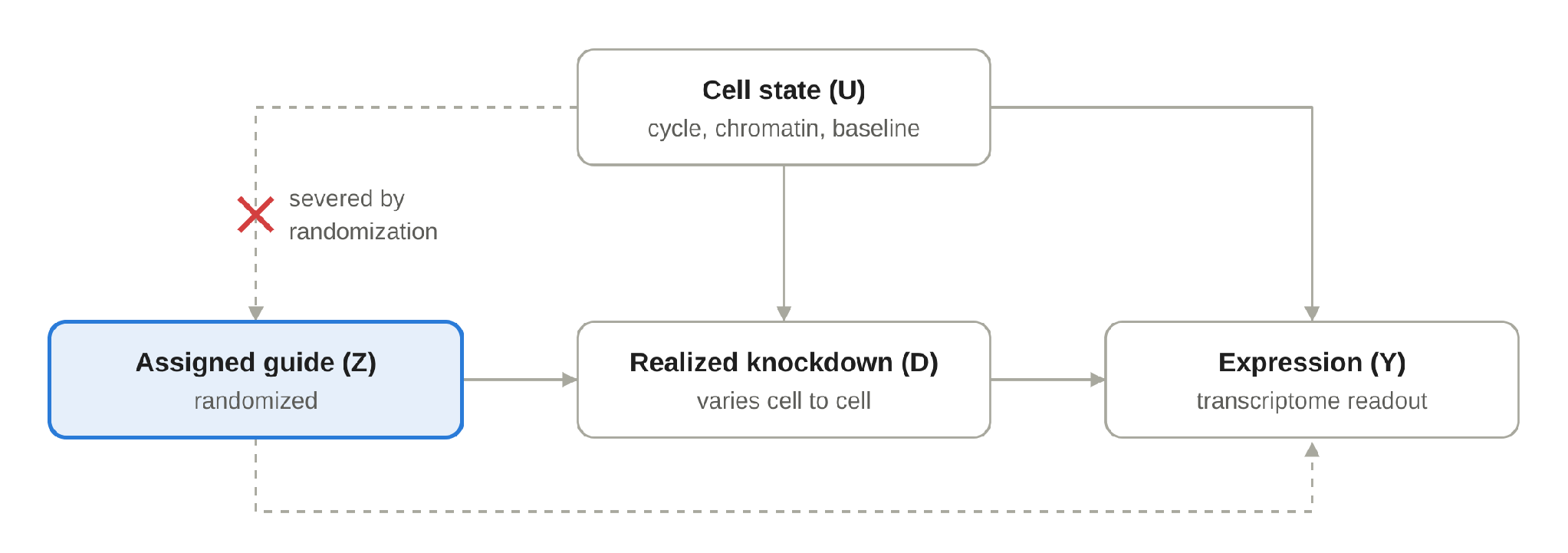}
\caption{Causal graph for one target in a pooled perturbation screen. Guide assignment (Z) is randomized, which severs the path from cell state (U) to Z, supporting identification of the intention-to-treat effect of Z on expression (Y) when the measurement, selection, and interference assumptions are satisfied. Realized knockdown (D) varies from cell to cell and remains confounded, because cell state, including cell-cycle phase, chromatin context and baseline expression, affects both D and Y. The dashed lower path represents effects of the guide that bypass the target, such as off-target activity and CRISPR machinery effects. Such pathways violate the exclusion restriction for using Z as an instrument for D. Identifying the effect of D on Y then requires a different identification strategy or additional defensible assumptions that explicitly address these pathways.}\label{fig:1}
\end{figure}

Under Poisson-random lentiviral delivery of guide RNA per-cell, the assignment of treatment can be assumed to be independent from germane features of the cell's prior state, such as its cell-cycle phase, chromatin context, or baseline expression. This independence severs the back-door path from cell state \(U\) to treatment (guide) assignment \(Z\), which observational single-cell studies cannot do. Critically, however, the realized effect of guide assignment \(D\), represented by the activation or suppression of the target gene, may indeed be affected by \(U\), since a cell's baseline expression of the target gene, chromatin accessibility, and cell-cycle phase can affect the magnitude of activation or suppression of the target gene \cite{Gilbert2014,Horlbeck2016}. Simultaneously, these characteristics represented by \(U\) would also be reflected in the cell's transcriptome-wide expression observation \(Y\). The distinction mirrors that between intention-to-treat and per-protocol effects in clinical trials: randomization protects the former, while the latter requires adjustment for whatever drives adherence or instrumental-variable assumptions \cite{Hernan2017,Angrist1996}. Figure~\ref{fig:1} illustrates this distinction between randomized guide assignment and realized target perturbation, highlighting the additional assumptions needed to interpret the latter causally.

For deep models, the dose-response between knockdown depth and downstream expression is a natural target for flexible instrumental-variable estimators such as deep IV \cite{Hartford2017}. These methods still depend on the exclusion restriction. A design-based alternative is to randomize assigned guide strength, for example with libraries of systematically attenuated guides \cite{Jost2020}. This can identify effects of assigned guide strength under appropriate design and measurement assumptions; identifying effects of achieved knockdown intensity still requires additional assumptions.

\subsubsection{The comparator defines the estimand}\label{the-comparator-defines-the-estimand}

In a pooled CRISPR screen, the unperturbed control group of cells has several possible definitions, and choosing a control cell group bears directly on the causal estimand one quantifies. In contrast to clinical trials, which feature a clearly-defined control group, pooled CRISPR screens offer at least three candidates: cells with no detected guide RNA, cells carrying only non-targeting guide RNA, and cells carrying targeting guide RNA for target genes besides gene \(A\), the target gene of interest for the test population.

Comparing the test population (i.e., cells with assigned guides targeting gene A) to the control population defined as cells with no guides detected may capture a contrast involving guide assignment, transduction, selection and CRISPR machinery, but cells with no detected guide are not necessarily an exchangeable untreated group. By contrast, a control cell population comprised of cells carrying only non-targeting guide RNA can more closely isolate the effect of targeting gene A separate from the signal that may be attributable to CRISPR machinery itself. Finally, adopting the population of cells carrying targeting guide RNA for target genes besides gene A may remove some shared responses, but does not guarantee cancellation of generic stress or proliferation effects; it quantifies the marginal effect of perturbing gene A relative to the pool of other perturbation responses contained in the experiment.

Each comparator defines a different contrast, provided its sampling and exchangeability assumptions are defensible, so the choice should follow from the scientific goal: the first for describing everything an intervention does, the second for asking whether targeting A has any effect, and the third for asking what is distinctive about A. A perturbation signature reported without its comparator has no defined estimand.

\subsubsection{What is not automatically causal in perturb-seq}\label{what-is-not-automatically-causal-in-perturb-seq}

\begin{figure}[htbp]
\centering
\includegraphics[width=\linewidth]{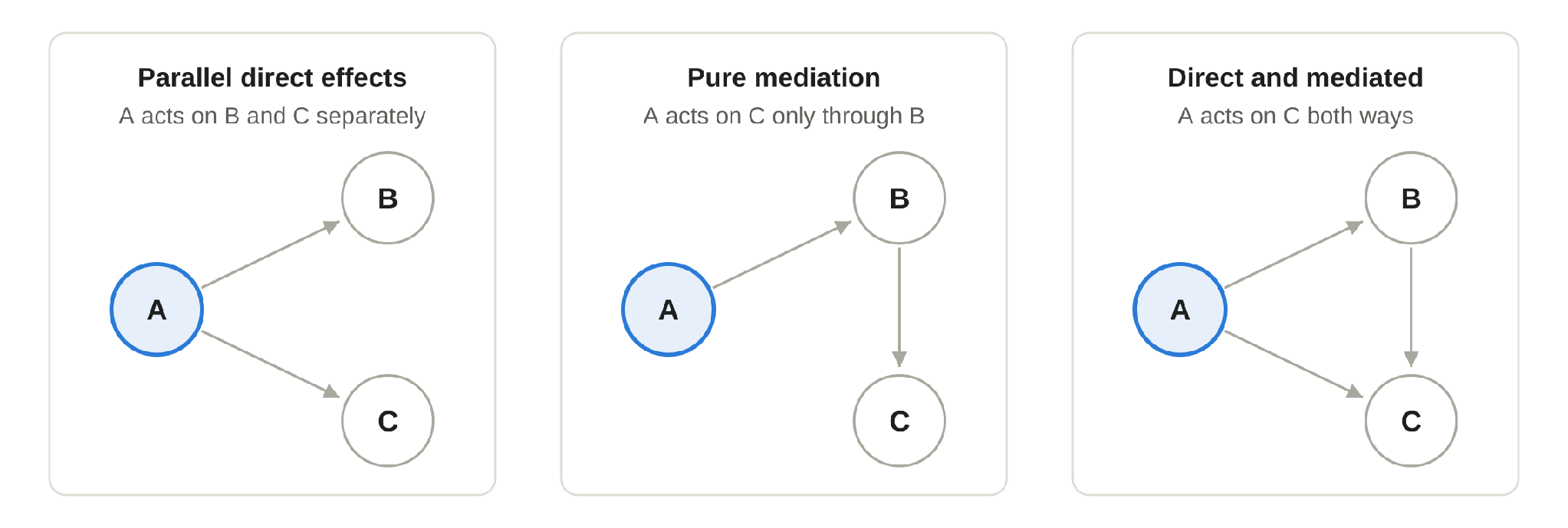}
\caption{Three causal structures consistent with the observation that knocking down gene A changes the expression of genes B and C. In the left panel, A acts on B and C separately; in the middle panel, A acts on C only through B; in the right panel, A acts on C both directly and through B. The shaded node is the perturbed gene. All three structures can produce the same total effects of A on B and on C. Even if these total effects are identified, linearity and acyclicity alone cannot distinguish the structures from a screen perturbing only A. Additional identifying restrictions or experiments perturbing B, alone or together with A, are needed.}\label{fig:2}
\end{figure}

A randomized Perturb-seq experiment can identify the total effect of guide assignment on average gene expression across the transcriptome (Y), provided outcome measurement, selection, and interference are appropriately addressed. However, inference regarding precisely how genes behave in a regulatory network to produce the observed effect is not automatically supported by perturb-seq data without additional assumptions. Figure~\ref{fig:2} illustrates three distinct gene-regulatory mechanisms that could produce the same observed response to perturbing gene A.

Recovering direct effects, which are the edges of a gene regulatory network, requires structural assumptions. Under linearity and acyclicity, the matrix of direct effects may be recoverable under further coverage and identification conditions from the matrix of total effects estimated across many single perturbations. The inspre method does this with a sparse approximate inverse \cite{Brown2025}, and Bayesian extensions quantify uncertainty in the inferred graph \cite{Han2025}. Feedback loops are common in transcriptional regulation and violate acyclicity, and unmeasured regulators such as proteins and metabolites violate causal sufficiency. Combinatorial perturbations, which knock down A and B together, may help distinguish direct and mediated effects, but require explicit additional assumptions.

Conditioning on post-treatment variables is a second problem. In snapshot data, everything measured in a cell is measured after the perturbation. Stratifying effects by cell cluster or state, filtering out cells that show no perturbation phenotype \cite{Papalexi2021}, or analyzing cells by their measured knockdown level all condition on variables the perturbation may have changed. These analyses can introduce selection bias, and they do not estimate conditional average treatment effects in the usual sense. Design-level variables such as cell line, donor and preassigned stimulation or sampling conditions offer especially interpretable pre-treatment effect modifiers; genuinely measured baseline features may also be useful when available. Comparing effects between stimulated and unstimulated pools is therefore a legitimate heterogeneity analysis, while comparing effects across post-perturbation clusters is not.

Survivor conditioning is a third. Only cells available for capture at readout are sequenced, so many expression-based comparisons are conditional on survival and capture. When a knockdown kills cells or slows their growth, the surviving cells differ from those that would have survived without it, and the contrast no longer compares like with like. This is the truncation-by-death problem. Principal stratification defines the effect among cells that would survive under either condition, an effect that is identifiable only under further assumptions \cite{Frangakis2002}. The problem is largest for essential genes, which are often the targets of most interest, and it grows at high multiplicity of infection (MOI).

Interference between cells can also break the design. Pooled cells share culture medium, so a perturbation that changes secreted factors or proliferation can affect neighboring cells and shift the population\textquotesingle s composition, which violates the stable unit treatment value assumption (SUTVA). Where this matters, for example in immune cells, it calls for arrayed designs or explicit models of paracrine effects.

Finally, every result above holds within one cell line under one protocol. Carrying conclusions to primary cells, organoids, in vivo systems or patients is a transportability problem \cite{Pearl2014}. Carrying them from genetic knockdown to a drug assumes the two interventions are equivalent, an assumption that differences in kinetics, degree of inhibition and non-catalytic (scaffolding) functions can break. Signature-reversal strategies, which match disease signatures against perturbation signatures \cite{Lamb2006}, depend on both assumptions.

\subsubsection{Intervention response prediction versus mechanism}\label{intervention-response-prediction-versus-mechanism}

A useful boundary emerges from these Perturb-seq examples. Randomized guide assignment can support a well-defined guide-versus-control contrast within a particular experimental system, subject to the actual sampling and analysis design. A model that forecasts the transcriptome for an unseen knockout is instead being assessed for out-of-sample intervention-response prediction. Recovering direct gene-regulatory edges or pathway mediation is a stronger mechanistic claim. Accordingly, a successful held-out-perturbation test should not be described as validation of an inferred molecular mechanism; confirmation requires experiments targeted to the mechanistic alternatives in Figure~\ref{fig:2}.

Not every useful deep perturbation model is a graph model. CellOT learns a neural optimal-transport mapping between separate populations of control and perturbed cells, with applications to drug and genetic response prediction \cite{Bunne2023}. This addresses a distinctive problem: destructive single-cell assays generally do not observe the same cell both before and after intervention. Agreement between predicted and observed post-perturbation distributions supports a distributional prediction claim. It does not, by itself, uniquely identify each cell\textquotesingle s unobserved counterfactual trajectory or prove a molecular mediation pathway; the learned coupling depends on additional modeling structure.

\subsection{Dose-response and translation across systems}\label{dose-response-and-translation-across-systems}

A drug dose is a manipulable exposure, but causal dose-response inference depends on how dose was assigned, what outcomes were measured, and whether results transport to new model systems. Deep methods may assist with nonlinear response surfaces and rich baseline covariates. Simpler pharmacological and statistical models may remain preferable when they provide interpretable parameters, adequate fit, and reliable uncertainty. Transport from cell lines to organoids, animal systems, or different cellular contexts should be treated as a separate scientific question rather than assumed from within-dataset predictive accuracy.

For example, suppose an assay randomizes replicate cultures among vehicle and four drug doses and measures viability. The dose-specific contrasts against vehicle are questions supported by the design, provided treatment allocation, outcome measurement, and unit of analysis are appropriate. Estimating a smooth response between those tested doses requires an interpolation model, which might be a Hill curve, spline, or neural network. Predicting effects at an untested high dose or in an organoid instead requires extrapolation or transportability assumptions. The comparison should therefore report uncertainty and held-out biological-replicate performance against well-specified pharmacological baselines, not merely overall predictive accuracy.

\subsection{Knowledge graphs: promising inputs, not automatic causal proof}\label{knowledge-graphs-promising-inputs-not-automatic-causal-proof}

Biomedical knowledge graphs (KGs) organize information about entities such as genes, proteins, pathways, diseases, compounds, and phenotypes into connected relationships. They can help researchers integrate heterogeneous evidence, find missing links, generate hypotheses, and introduce biological structure into machine learning. For example, Hetionet linked diverse biomedical resources to support drug-repurposing prioritization \cite{Himmelstein2017}; broader drug-discovery KG applications are reviewed by James and Hennig \cite{James2024} and Serra et al. \cite{Serra2025}.

A critical distinction is necessary: an edge in a biomedical KG may mean \emph{interacts with}, \emph{is associated with}, \emph{is annotated to}, or \emph{treats}. These relationships are not interchangeable with arrows in a causal DAG, and KG link-prediction systems can inherit evidence and literature biases \cite{MacLean2021}. A graph neural network trained to predict missing KG links does not thereby identify effects of intervening on a target. Credible causal use of KGs may instead involve encoding prior mechanistic hypotheses, specifying which relations are plausibly causal, and testing predictions with perturbational or otherwise identifying evidence.

Evaluation of KG-informed models should address three practical questions: (i) what biological knowledge enters the model; (ii) which assumptions are encoded and how uncertain they are; and (iii) which experiment or external dataset could challenge a proposed causal relation. These questions help distinguish \emph{knowledge-informed prediction} from \emph{causal identification}.

For preclinical intervention studies, the meaning of each relationship determines how that evidence can be used. An annotation can assign a gene to a biological process, whereas a physical interaction records evidence of molecular contact. Coexpression captures shared variation across samples, while a perturbation relation records a measured response under a specified intervention. These distinctions guide the choice of graph and the interpretation of predictions \cite{MacLean2021,James2024}. For example, a pathway annotation can help select genes for a screen when the pathway is implicated in the measured phenotype. The underlying evidence should be checked against the cell model and intervention under study. Each relation should retain its source and experimental context, with database versions recorded for reproducibility \cite{Serra2025}. For perturbation relations, direction and effect sign should be represented where the supporting evidence permits. This gives each connection a meaning that can be checked against experimental observations.

Structured knowledge enters deep models through architectural constraints or through representations learned from a graph. GEARS uses two graphs to predict expression after single or paired genetic perturbations \cite{Roohani2024}. One graph captures gene coexpression in the training data. The other links genes with similar Gene Ontology (GO) annotations, allowing information to pass between functionally related genes. TxPert combines several sources of prior knowledge, including STRING and GO, with graphs derived from perturbation screens \cite{Wenkel2026}. Its graph encoder represents the perturbation, and a separate encoder represents the cell state before perturbation. Combining these representations allows the model to predict expression after perturbation. Graph rewiring experiments in TxPert assess whether the biological connections contribute to prediction. Its strongest configurations also use proprietary graphs, so comparisons should state which knowledge sources are available to each method. These models can help select perturbations for further study. Estimating a causal effect further requires a defined intervention contrast and the identification assumptions introduced earlier.

DrugCell shows how structured biological knowledge can guide an experimentally testable treatment hypothesis \cite{Kuenzi2020}. The model organizes its cellular component around the GO hierarchy and combines tumor genotype information with a representation of drug chemistry. This architecture lets investigators assess which biological subsystems contribute to drug response predictions. 
Existing combination data supported synergy between etoposide and AKT or MEK inhibition. The investigators then tested the target relationships by combinatorial CRISPR experiments in A549 lung cancer cells. Paired knockouts targeting topoisomerase II and\emph{MAP2K1} reduced cell viability more than the corresponding single knockouts. \emph{APC} served as a negative control and did not show the same pattern. These experiments supported the selected interaction in that cellular setting. The model\textquotesingle s pathway scores identified combinations for testing, and the experimental comparisons supplied evidence for their effects. The evaluation framework below provides criteria for assessing these claims.

The three structured-knowledge examples above illustrate a useful validation gradient. GEARS and TxPert test whether graph-informed models predict unseen perturbation responses; this is evidence about predictive generalization, not automatically about intervention-effect identification or graph-edge direction \cite{Roohani2024,Wenkel2026}. TxPert also reports graph rewiring and graph-source ablations, which test whether prior network information improves prediction under the study\textquotesingle s splits. DrugCell goes an important step further by using model-prioritized pathways to motivate combinatorial CRISPR and drug-combination experiments \cite{Kuenzi2020}. Those experiments provide evidence for particular interactions in tested systems; they do not establish that every learned subsystem score is a unique causal mechanism. Table~\ref{tab:1} summarizes the biological knowledge sources, prediction tasks, and validation strategies used in GEARS, TxPert, and DrugCell.

\subsection{Cross-case synthesis: what does the evidence support?}\label{cross-case-synthesis-what-does-the-evidence-support}

The examples motivate the claim-specific evaluation framework and eight-study audit below.

\section{Evaluating Deep Causal Claims in Preclinical Research}\label{evaluating-deep-causal-claims-in-preclinical-research}

\subsection{A transparent, claim-based evidence sample}\label{a-transparent-claim-based-evidence-sample}

We purposively selected eight studies and benchmarks to illustrate randomized assignments, unpaired-cell response prediction, graph-informed generalization, experimental follow-up, and model assessment: DrugCell, genome-scale Perturb-seq, CellOT, GEARS, the simple-baseline benchmark, scPerturBench, TxPert, and calibrated metrics \cite{Kuenzi2020,Replogle2022,Bunne2023,Roohani2024,AhlmannEltze2025,Wei2026,Wenkel2026,Miller2026}. The sample is illustrative; no systematic screening, independent dual extraction, risk-of-bias grading, or meta-analysis was performed.

For each study, the audit considers the task, intervention and comparator, measurement and independent units, model role, split, baseline, validation, and inferential limits. Prediction targets are recorded as such rather than assigned unsupported causal estimands. Unassessed items should not be interpreted as unreported by the original authors.

Table~\ref{tab:2} connects preclinical research objectives with targets, credible alternatives, and supporting evidence.

Several principles follow. First, identification precedes flexible estimation: a more accurate fitted response surface does not cure a missing comparison group or an invalid adjustment set. Second, evaluation should include baseline estimators appropriate for the design. For models using biological graphs, compare the original graph with rewired or removed connections, and give simpler models access to equivalent prior information. Record graph versions and exclude test outcomes from graph construction. Metric calibration should establish whether the score separates a suitable positive control from an uninformative predictor \cite{Miller2026}. For expression predictions, report errors in effect magnitude alongside the ability to distinguish perturbations. Third, uncertainty should reflect experimental replication and the entire analysis pipeline. Fourth, validation must match the claim: held-out prediction assesses forecasting, whereas mediation or mechanistic claims require additional evidence. Evidence used to validate a pathway claim should be independent of the annotations that defined it. Finally, data leakage, batch confounding, and extrapolation outside observed conditions should be reported transparently \cite{AhlmannEltze2025,Wei2026,Lee2026}.

\subsection{Evidence audit across representative studies}\label{evidence-audit-across-representative-studies}

Table~\ref{tab:3} contrasts reported evidence with justified conclusions for eight studies. Its labels are editorial interpretations, not independent replications or formal quality assessments.

The studies illustrate distinct forms of validation, each supporting different scientific conclusions. In genome-scale Perturb-seq, the guide-assignment contrast is interpreted through the experimental design, whereas target knockdown intensity, cell survival, and direct gene regulation present separate identification issues \cite{Replogle2022}. CellOT estimates a mapping between observed control and perturbed distributions rather than uniquely observing both potential outcomes for an individual cell \cite{Bunne2023}. GEARS and TxPert evaluate generalization to held-out perturbations or contexts; knowledge-graph ablations test whether supplied network structure helps prediction, not whether graph arrows identify molecular causes \cite{Roohani2024,Wenkel2026}. DrugCell illustrates a different step: selected computational hypotheses were followed by experiments, supporting particular tested interactions without validating every model explanation \cite{Kuenzi2020}.

The comparative benchmarking papers also clarify why a single model leaderboard is insufficient. Ahlmann-Eltze, Huber, and Anders \cite{AhlmannEltze2025} found that seven evaluated deep models did not beat carefully constructed simple baselines in their benchmark tasks. Wei et al. \cite{Wei2026} evaluated 27 methods on 29 datasets across different perturbation and cell-context generalization settings. Miller et al. \cite{Miller2026} demonstrated across 14 datasets and 18 metrics that some commonly used metrics can be insensitive to meaningful perturbation prediction, while calibrated metrics can reveal improvements over uninformative baselines. These findings concern different comparators and estimands: outperforming a no-change or mean predictor under a calibrated metric is not equivalent to outperforming a strong linear or mechanistic model, and neither result alone establishes causal identification. Rankings should therefore be reported conditional on the data, split, baseline, and metric.

\subsection{Validation should match the scientific claim}\label{validation-should-match-the-scientific-claim}

Validation should match the strength of the stated claim. For an effect of assigned intervention, audit randomization or exchangeability, comparator definition, independent biological replication, selection into readout, and uncertainty for the experimental unit. For prediction of unseen perturbations, hold out the relevant interventions or biological contexts before feature selection, graph construction, model tuning, and normalization steps that could leak test responses. For distributional response prediction, compare predicted and observed distributions using task-sensitive metrics while separating marginal population agreement from unobserved cell-level pairings. For direct or mediated mechanisms, ask for targeted interventions, negative controls, rescue or combination experiments, and explicit structural assumptions. For transfer across models or species, require independent biological systems and a statement of the proposed transport assumptions.

We recommend three complementary components of quantitative evaluation where the data permit: (i) an effect-relevant error or calibration criterion, such as signed perturbation-change error or interval coverage for an identified aggregate effect; (ii) a discrimination or ranking criterion targeted to the actual experimental decision; and (iii) comparison against informative and uninformative baselines, with biological replicate or plate-level uncertainty. No single metric adequately captures all three goals. Metrics must be calibrated for the task and the available positive and negative controls; the perturbation signal should be distinguished from errors dominated by unchanged genes. Where biological ground truth for an individual counterfactual or a causal graph edge is unavailable, predictive error must not be relabeled causal-effect error.

\subsection{Reporting, reproducibility, and limitations}\label{reporting-reproducibility-and-limitations}

For transparent reuse, authors can report the scientific claim; intervention and comparator; independent biological unit; assignment and selection process; identification assumptions; model\textquotesingle s predictive or causal target; matched baseline and access to prior knowledge; train/test partition and leakage safeguards; metrics and uncertainty; and orthogonal experimental or external validation. A structured evidence matrix and accompanying codebook can support transparent documentation of these criteria and facilitate independent evaluation of the reviewed studies.

Missing entries should prompt a check of the original articles and supplements, not an automatic negative quality score. This framework is an editorial checklist, not a validated rating scale; its inter-reviewer reliability and usefulness for method selection have not yet been established.

Broader conclusions about the prevalence of causal overclaims or comparative model performance require a systematic search, independent extraction, and task-matched analysis.

\section{Research Opportunities and Collaborative Roadmap}\label{research-opportunities-and-collaborative-roadmap}

\subsection{From illustrative evidence to testable priorities}\label{from-illustrative-evidence-to-testable-priorities}

Table~\ref{tab:4} identifies five research priorities arising from the evidence audit and proposes evaluation strategies and evidence requirements.

\section{Discussion}\label{discussion}

The reviewed studies distinguish randomized assignment effects, predictive generalization, and mechanistic support. These complementary achievements motivate claim-specific evaluation rather than architecture-based judgments.

Nonlinear models and learned representations may improve high-dimensional prediction or transfer, but their benefits require comparisons against appropriate alternatives. The benchmark studies illustrate sensitivity to baselines, splits, and metrics \cite{AhlmannEltze2025,Wei2026,Miller2026}.

This review has several limitations. The eight-study extraction is purposive, not a systematic survey; there was no comprehensive database search, independent risk-of-bias assessment, meta-analysis, or new experimental replication. The proposed tables and checklist are editorial guidance, not a validated rating instrument. The reviewed studies also represent heterogeneous tasks, from randomized guide contrasts to unpaired-cell distribution prediction and graph-based candidate prioritization. Their numerical performance cannot be ranked on a common scale without task-matched data and metrics.

Public availability of the evidence matrix and extraction criteria would facilitate independent scrutiny and reuse.

\section{Conclusion}

Preclinical causal AI will be most informative when models are judged by the scientific intervention question they answer and the evidence that supports that answer. Deep learning can be valuable for complex biological measurements, but it cannot replace valid comparisons, identification assumptions, independent replication, or mechanistic experiments. This review provides an estimand-first evaluation framework that connects preclinical research questions with experimental design, identification assumptions, appropriate model comparisons, and evidence required to support causal or predictive claims. The resulting research agenda prioritizes credible model comparisons, uncertainty assessment that respects biological replication, and independent experimental validation of predicted responses and proposed mechanisms.

\section{Expert Opinion}

We believe that the near-term value of deep learning in preclinical discovery lies in improving the choice of experiments, rather than in replacing experiments with predictions. A model that ranks candidate targets can be useful even when its scores do not have a causal interpretation. The relevant operational question is whether model-guided selection identifies more informative interventions than a feasible alternative under the same experimental budget. A prospective comparison of selection strategies, with predefined success criteria and independent biological replication, would therefore be more informative for adoption than another retrospective leaderboard alone. Teams should make the intended decision explicit before selecting an architecture or an evaluation metric.

A practical implementation would separate three levels of evidence in discovery workflows. First, predictions can prioritize candidates for testing, with performance evaluated against appropriately informed statistical or mechanistic baselines. Second, an intervention experiment can support an assignment-effect estimate for the tested system, with uncertainty reflecting biological replication and the assignment process. Third, mechanistic claims require additional experiments that discriminate plausible pathways. This separation can help prevent premature escalation of a candidate based on an attractive pathway visualization or a well-performing embedding. It also allows a simpler method to remain the preferred tool when the decision and experimental design do not require high-dimensional representation learning.

Several barriers to adoption are methodological rather than computational. Variation in guide efficacy, post-intervention selection, dependence among cells, limited biological replication, and incomplete coverage of cellular contexts can constrain the causal questions that an assay can answer. Increasing model size cannot remove these constraints. Shared reporting of intervention definitions, controls, graph provenance, data partitions, and uncertainty would make independent evaluation easier. For graph-informed models, comparisons should distinguish the benefit of access to external biological information from the benefit of a particular neural architecture. These practices could be implemented within existing discovery pipelines without requiring all teams to adopt the same model family.

Near-term work does not require a new neural architecture or a large wet-lab experiment. A more comprehensive evidence synthesis would benefit from a documented literature search, independent verification of study-level extractions, and public availability of the corresponding evidence matrix and codebook. More ambitious projects would require prospective design and additional data. Examples include testing predicted interventions in previously unseen cellular systems; randomizing guide strengths to assess a graded perturbation response; and using orthogonal rescue or combinatorial experiments to challenge proposed mechanisms. Such studies should prespecify intervention contrasts and scientific decision criteria, and report uncertainty at the level of independent experimental units. The present review identifies these as opportunities, not conclusions demonstrated by its small evidence sample.

Over the next five years, we anticipate that increasingly large perturbation resources will make prediction across genes and cellular contexts more feasible, but the value of these resources for causal decision-making will depend on their experimental design and external validation. We would prioritize benchmarks that reserve entire biological contexts, preserve intervention and comparator definitions, and reward uncertainty estimates that are informative for experimental decisions. Where feasible, prospective experiments should compare model-selected candidates against candidates selected by established biological or statistical approaches. For mechanistic applications, orthogonal perturbations and rescue experiments should test competing explanations rather than simply confirm the direction of a predicted response.

The longer-term goal is a discovery workflow in which the strength of each claim is traceable to the evidence supporting it. Such a workflow would make it easier for biologists, statisticians, and machine-learning researchers to agree on when further experimental investment is justified. We do not expect a single neural architecture or benchmark to provide that standard across all applications. Instead, the evaluation should remain conditional on the intervention, the biological system, and the scientific decision. The framework proposed here is a starting point for that evaluation, and its practical usefulness should itself be assessed in future studies.

\section*{Funding}

Authors declare no funding support.

\section*{Declaration of Interest}

Siddhesh Kulkarni is a full-time employee of
Bristol Myers Squibb. Carter Allen, Miles Xi,
and Yushi Liu are full-time employees of
Eli Lilly and Company. Leon Shi is a full-time
employee of Pfizer Inc.

\section*{Author Contributions}

\textbf{Siddhesh Kulkarni:} Conceptualization, Methodology,
Investigation, Writing -- original draft,
Writing -- review \& editing, Project administration.

\textbf{Carter Allen:} Methodology, Investigation,
Visualization, Writing -- original draft,
Writing -- review \& editing.

\textbf{Miles Xi:} Investigation, Writing -- original draft,
Writing -- review \& editing.

\textbf{Leon Shi:} Writing -- review \& editing.

\textbf{Yushi Liu:} Writing -- original draft,
Writing -- review \& editing.
\printbibliography[title={References}]

\clearpage
\begingroup\small\singlespacing
\setlength{\LTpre}{8pt}
\setlength{\LTpost}{8pt}
\begin{longtable}{@{}>{\raggedright\arraybackslash}p{(\textwidth-6\tabcolsep)*\real{0.24}}>{\raggedright\arraybackslash}p{(\textwidth-6\tabcolsep)*\real{0.23}}>{\raggedright\arraybackslash}p{(\textwidth-6\tabcolsep)*\real{0.23}}>{\raggedright\arraybackslash}p{(\textwidth-6\tabcolsep)*\real{0.30}}@{}}
\caption{Biological knowledge and validation in three representative preclinical prediction models.}\label{tab:1}\\
\toprule
\textbf{Study and knowledge source} & \textbf{Use in the model} & \textbf{Prediction task} & \textbf{Validation} \\
\midrule
\endfirsthead
\caption[]{(continued)}\\
\toprule
\textbf{Study and knowledge source} & \textbf{Use in the model} & \textbf{Prediction task} & \textbf{Validation} \\
\midrule
\endhead
\midrule
\multicolumn{4}{r}{\footnotesize Continued on next page}\\
\endfoot
\bottomrule
\endlastfoot
GEARS \cite{Roohani2024}\newline Training data coexpression and shared GO annotations & Gene and perturbation representations learned from two graphs & Expression after unseen single or paired perturbations & Held-out perturbations in existing screens, with the split defining the generalization task \\[4pt]
TxPert \cite{Wenkel2026}\newline STRING, GO and proprietary graphs from perturbation screens & Graph representations combined with the cell state before perturbation & Expression after unseen perturbations and transfer across cell lines & Graph ablation and held-out perturbations. Transfer tests retained controls from the target cell line \\[4pt]
DrugCell \cite{Kuenzi2020}\newline GO hierarchy & Ontology constrains the cellular network architecture & Drug response and combination hypotheses & Combination assays and combinatorial CRISPR for selected targets \\[4pt]
\end{longtable}
\endgroup
\clearpage
\begingroup\small\singlespacing
\setlength{\LTpre}{8pt}
\setlength{\LTpost}{8pt}
\begin{longtable}{@{}>{\raggedright\arraybackslash}p{(\textwidth-6\tabcolsep)*\real{0.20}}>{\raggedright\arraybackslash}p{(\textwidth-6\tabcolsep)*\real{0.22}}>{\raggedright\arraybackslash}p{(\textwidth-6\tabcolsep)*\real{0.25}}>{\raggedright\arraybackslash}p{(\textwidth-6\tabcolsep)*\real{0.33}}@{}}
\caption{Question-led framework for evaluating causal and predictive claims in preclinical drug discovery. The framework provides guidance for assessing scientific questions, model comparisons, and supporting evidence; it is not a validated scoring instrument.}\label{tab:2}\\
\toprule
\textbf{Scientific question} & \textbf{Causal target / claim} & \textbf{Credible baseline / alternative} & \textbf{Primary evidence and evaluation} \\
\midrule
\endfirsthead
\caption[]{(continued)}\\
\toprule
\textbf{Scientific question} & \textbf{Causal target / claim} & \textbf{Credible baseline / alternative} & \textbf{Primary evidence and evaluation} \\
\midrule
\endhead
\midrule
\multicolumn{4}{r}{\footnotesize Continued on next page}\\
\endfoot
\bottomrule
\endlastfoot
Does knockout change phenotype? & Mean perturbation effect versus control & Difference in means; design-adjusted regression & Randomized controls; independent biological replicates; effect estimates and uncertainty intervals \\[4pt]
Does response vary by cell state? & Conditional perturbation effect & Regression with interactions; splines; hierarchical or tree-based models & Pre-intervention cell-state information; overlap; held-out batches and contexts; reliable estimation of heterogeneity \\[4pt]
Can we predict responses to unseen perturbations? & Out-of-sample intervention-response prediction & Linear, pathway-informed, or other established predictors & Held-out perturbations; comparable model inputs; strong baselines; perturbation-sensitive metrics and uncertainty \\[4pt]
Does a target act through a pathway? & Direct or mediated mechanistic effect & Prespecified mechanistic models; experimentally supported pathway hypotheses & Mechanistic assumptions; perturbation/rescue experiments; negative controls; sensitivity analyses \\[4pt]
What happens at a new dose? & Dose-response intervention curve & Hill models; splines; established pharmacological models & Dose support; interpolation versus extrapolation; uncertainty; independent experimental validation \\[4pt]
Will an effect transfer to a new system? & Transported causal effect or cross-system response prediction & Established regression or pathway-informed models & Held-out biological systems; relevant effect modifiers; transportability assumptions; independent validation \\[4pt]
\end{longtable}
\endgroup
\clearpage
\begingroup\small\singlespacing
\setlength{\LTpre}{8pt}
\setlength{\LTpost}{8pt}
\begin{longtable}{@{}>{\raggedright\arraybackslash}p{(\textwidth-6\tabcolsep)*\real{0.17}}>{\raggedright\arraybackslash}p{(\textwidth-6\tabcolsep)*\real{0.23}}>{\raggedright\arraybackslash}p{(\textwidth-6\tabcolsep)*\real{0.33}}>{\raggedright\arraybackslash}p{(\textwidth-6\tabcolsep)*\real{0.27}}@{}}
\caption{Scientific claims, supporting evidence, and inferential limitations across eight representative preclinical studies and methodological benchmarks.}\label{tab:3}\\
\toprule
\textbf{Study} & \textbf{Target / question} & \textbf{Reported evidence} & \textbf{Limit of inference} \\
\midrule
\endfirsthead
\caption[]{(continued)}\\
\toprule
\textbf{Study} & \textbf{Target / question} & \textbf{Reported evidence} & \textbf{Limit of inference} \\
\midrule
\endhead
\midrule
\multicolumn{4}{r}{\footnotesize Continued on next page}\\
\endfoot
\bottomrule
\endlastfoot
DrugCell (2020) \cite{Kuenzi2020} & GO-informed drug response / prioritized combinations & Drug-response benchmarking and experimental validation of selected hypotheses using drug combinations and combinatorial CRISPR perturbations. & Does not identify every attributed pathway as a unique mediator \\[4pt]
Perturb-seq (2022) \cite{Replogle2022} & Measured outcomes after assigned genetic guides & Genome-scale CRISPRi perturbations with single-cell transcriptomic readouts and comparisons against non-targeting guide controls. & Achieved knockdown and direct network edges need more assumptions \\[4pt]
CellOT (2023) \cite{Bunne2023} & Predict treated-cell distributions from unpaired cells & Distribution-level prediction benchmarks for drug perturbations and held-out biological contexts, including patients and species. & Individual-cell counterfactual pairing is model-dependent \\[4pt]
GEARS (2024) \cite{Roohani2024} & Predict unseen single / paired perturbations & Prediction benchmarks for unseen single-gene and combinatorial perturbations, comparisons with baseline models, and knowledge-graph ablation analyses. & Graph links and inferred pathways are not thereby causal \\[4pt]
Linear baseline study (2025) \cite{AhlmannEltze2025} & Test deep perturbation models against simple predictors & Benchmark of five foundation models and two other deep-learning models against simple linear, additive, and mean-prediction baselines for single- and double-gene perturbation prediction. & Relative predictive performance does not test mechanism \\[4pt]
scPerturBench (2026) \cite{Wei2026} & Compare generalization across contexts and perturbations & Benchmark of 27 perturbation-response prediction methods across 29 datasets using six complementary metrics, including evaluations of generalization to unseen cellular contexts and perturbations. & No single method ranking or causal identification follows \\[4pt]
TxPert (2026) \cite{Wenkel2026} & Graph-informed prediction for new perturbations / contexts & Out-of-distribution prediction benchmarks for unseen single and combinatorial perturbations and unseen cell lines, with comparisons against baseline models and ablations of biological knowledge graphs. & Graph utility does not establish causal graph structure \\[4pt]
Calibrated metrics (2026) \cite{Miller2026} & Test whether metrics detect perturbation-related signal & Metric-calibration analysis across 14 perturbation datasets and 18 evaluation metrics, using positive and negative controls to assess sensitivity and compare deep-learning models against baseline predictors. & Outperforming an uninformative baseline does not establish superiority over strong statistical alternatives or demonstrate causal identification. \\[4pt]
\end{longtable}
\endgroup
\clearpage
\begingroup\small\singlespacing
\setlength{\LTpre}{8pt}
\setlength{\LTpost}{8pt}
\begin{longtable}{@{}>{\raggedright\arraybackslash}p{(\textwidth-4\tabcolsep)*\real{0.22}}>{\raggedright\arraybackslash}p{(\textwidth-4\tabcolsep)*\real{0.35}}>{\raggedright\arraybackslash}p{(\textwidth-4\tabcolsep)*\real{0.43}}@{}}
\caption{Research priorities for deep learning and causal inference in preclinical drug discovery, with proposed evaluation strategies and evidence requirements.}\label{tab:4}\\
\toprule
\textbf{Research priority} & \textbf{Testable question} & \textbf{Minimum evidence for a useful comparison} \\
\midrule
\endfirsthead
\caption[]{(continued)}\\
\toprule
\textbf{Research priority} & \textbf{Testable question} & \textbf{Minimum evidence for a useful comparison} \\
\midrule
\endhead
\midrule
\multicolumn{3}{r}{\footnotesize Continued on next page}\\
\endfoot
\bottomrule
\endlastfoot
Assigned intervention versus achieved knockdown & Does a flexible model improve inference about knockdown intensity without conflating it with randomized guide assignment? & Define guide-assignment effects separately; randomize assigned guide strength where feasible; justify additional assumptions for achieved knockdown effects; evaluate replicate-aware uncertainty. \\[4pt]
Transport across biological contexts & Which intervention effects or response predictions transfer from one cell line, donor, organoid, or experimental system to another? & Hold out entire contexts; test matched simple baselines; calibrate uncertainty and validate on independent biological systems. \\[4pt]
Knowledge-graph contribution & Does a biological graph improve perturbation selection beyond a model with equivalent data but no graph? & Preserve graph provenance; compare intact, rewired, and graph-free models; prevent leakage and test selected interventions independently. \\[4pt]
Mechanism versus signature & Can candidate direct and mediated pathways be distinguished beyond a shared perturbation response signature? & Specify competing mechanisms; add mediator, rescue, or combinatorial interventions; report sensitivity to structural assumptions. \\[4pt]
Effect-relevant model evaluation & When do deep estimators improve estimation of an intervention effect or the quality of an experimental decision relative to strong statistical alternatives? & Use effect-aligned metrics, informative controls, comparably informed baselines, independent replicates, and uncertainty intervals. \\[4pt]
\end{longtable}
\endgroup
\end{document}